\documentclass[prd,aps,showpacs,tightenlines, 10pt, reprint,nofootinbib,superscriptaddress,floatfix,twocolumn]{revtex4-2}

\usepackage[utf8]{inputenc} 
\usepackage{acronym}
\usepackage{amsmath}
\usepackage{amsthm}  
\usepackage{amssymb}
\usepackage{mathtools}
\usepackage{phaistos}
\usepackage{graphicx}
\usepackage[section]{placeins}
\usepackage{physics} 
\usepackage{IEEEtrantools}  
\usepackage{xspace}
\usepackage{cancel}
\usepackage[normalem]{ulem}  
\usepackage{array}
\newcolumntype{C}[1]{>{\centering\let\newline\\\arraybackslash\hspace{0pt}}m{#1}}
\usepackage{cellspace}
\usepackage{comment}
\usepackage{epsfig}
\usepackage{multirow} 
\usepackage{color}
\usepackage[export]{adjustbox} 
\usepackage{floatrow}
\usepackage{float}
\usepackage{makecell}
\usepackage[titles]{tocloft}
\usepackage{titlesec}
\usepackage{verbatim}
\usepackage{csquotes}
\usepackage{xcolor}
\usepackage{ragged2e}
\usepackage{orcidlink}

\newfloatcommand{capbtabbox}{table}[][\FBwidth]
\usepackage{tabularx}
\usepackage{units}
\usepackage[T1]{fontenc}
\usepackage[normalem]{ulem} 
\usepackage{slashed}
\usepackage{bbold}
\usepackage[absolute,overlay]{textpos}
\usepackage{hyperref}
\hypersetup{
    colorlinks,
    linkcolor={red!60!black},
    citecolor={blue!50!black},
    urlcolor={blue!80!black}
}
\allowdisplaybreaks

\advance\cftsecnumwidth 0.5em\relax
\advance\cftsubsecindent 0.5em\relax
\advance\cftsubsecnumwidth 0.5em\relax

\newcommand{\rmi}[1]{{\mbox{\scriptsize #1}}}
\newcommand{\rmii}[1]{{\mbox{\tiny\rm{#1}}}}
\newcommand{\MPl}{M_\mathrm{Pl}}

\newcommand{\MeV}{\mathrm{MeV}}
\newcommand{\GeV}{\mathrm{GeV}}
\newcommand{\TeV}{\mathrm{TeV}}

\newcommand{\UBL}{U(1)_\rmii{B-L}}
\newcommand{\mZPrime}{m_\rmii{$Z^\prime$}}
\newcommand{\gbl}{g_\rmii{B-L}}
\newcommand{\gBLThree}{g_{\rmii{B-L},3}}

\newcommand{\MZPrime}{M_\rmii{$Z^\prime$}}
\newcommand{\MN}{M_\rmii{$N$}}

\newcommand{\MZ}{m_\rmii{Z}}

\newcommand{\mD}{m_\rmii{D}}
\newcommand{\mDTilde}{\Tilde{m}_\rmii{D}}
\newcommand{\hThreeTilde}{\tilde{h}_3}
\newcommand{\mDPrime}{m^\prime_\rmii{D}}
\newcommand{\hThreePrime}{h^\prime_3}

\newcommand{\SUThreec}{SU(3)_\rmii{c}}
\newcommand{\SUTwoL}{SU(2)_\rmii{L}}
\newcommand{\UOneY}{U(1)_\rmii{Y}}

\newcommand{\lamh}{\lambda_h}
\newcommand{\lamphi}{\lambda_\varphi}
\newcommand{\lamp}{\lambda_p}
\newcommand{\BminL}{\mathrm{B-L}}

\newcommand{\lamphiThree}{\lambda_{\varphi,3}}
\newcommand{\lampThree}{\lambda_{p,3}}

\newcommand{\mPhiThree}{m_{\varphi,3}}
\newcommand{\mZPrimeZero}{m_\rmii{$Z^\prime_0$}}
\newcommand{\mBZero}{m_\rmii{$B_0$}}

\newcommand{\Tc}{T_c}
\newcommand{\Ti}{T_i}
\newcommand{\Tp}{T_p}

\newcommand{\TRH}{T_\rmi{rh}}
\newcommand{\Tqcd}{T_\rmii{QCD}}
\newcommand{\vhqcd}{v_{h}^\rmii{QCD}}
\newcommand{\vhqcdThree}{v_{h,3}^\rmii{QCD}}

\newcommand{\NRi}{N_\rmii{R}^i}

\newcommand{\Vcw}{V_\rmi{cw}}
\newcommand{\VT}{V_\rmii{T}}
\newcommand{\Veff}{V_\rmi{eff}}

\newcommand{\Vtree}{V_\rmi{tree}}

\newcommand{\nN}{n_\rmii{$N$}}

\newcommand{\diff}{{\rm d}}

\newcommand{\kcol}{\kappa_\rmi{col}}
\newcommand{\ksw}{\kappa_\rmi{sw}}
\newcommand{\nZPrime}{n_\rmii{Z'}}

\newcommand{\astar}{a_\star}
\newcommand{\arh}{a_\rmi{rh}}

\newcommand{\VeffLT}{\Veff^\rmi{4d}}

\newcommand{\VEFT}{V^\rmii{EFT}}

\titleformat{\section}
  {\centering\normalfont\fontsize{10}{15}\bfseries}{\thesection}{1em}{}
\titleformat{\subsection}
  {\centering\normalfont\fontsize{10}{15}\bfseries}{\thesubsection}{1em}{}

\begin{document}

\begin{textblock*}{\textwidth}[1,0](200mm,10mm)
\noindent
\flushright
KA-TP-37-2026
\end{textblock*}

\vspace*{0.05cm}
\title{Sterile neutrino dark matter and gravitational waves in a supercooled Universe}

\author{Jondalar Kuß}
\email{j.kuss@physik.uni-bielefeld.de} 
\affiliation{Fakult\"at f\"ur Physik, Universit\"at Bielefeld, 33501 Bielefeld, Germany}

\author{Laura Sagunski\,\orcidlink{0000-0002-3506-3306}}
\email{sagunski@itp.uni-frankfurt.de} 
\affiliation{Institute for Theoretical Physics, Goethe University, 60438 Frankfurt am Main, Germany}

\author{Daniel Schmitt\,\orcidlink{0000-0003-3369-2253}}
\email{daniel.schmitt@kit.edu} 
\affiliation{Institute for Astroparticle Physics (IAP), Karlsruhe Institute of Technology (KIT), Hermann-von-Helmholtz-Platz 1, 76344 Eggenstein-Leopoldshafen, Germany}
\affiliation{Institute for Theoretical Physics (ITP), Karlsruhe Institute of Technology (KIT), Wolfgang-Gaede-Str.~1, 76131 Karlsruhe, Germany}

\date{\today}
\begin{abstract}
We show that the classically conformal $\UBL$ extension of the Standard Model yields sterile neutrino dark matter together with a gravitational wave~(GW) background.
In the absence of tree-level mass terms, the electroweak scale is generated dynamically through radiative $\UBL$ symmetry breaking.
This leads to a period of supercooling in the early Universe, which ends in a first-order phase transition.
We study the phase transition dynamics employing next-to-leading order high-temperature dimensional reduction.
For negligible active-sterile neutrino mixing, we compute the post-reheating freeze-in production of sterile neutrinos via $Z'$-mediated interactions with the primordial plasma.
We determine the parameter space consistent with the observed dark matter relic abundance for different sterile neutrino masses. 
Only a small part of this region is within reach of future GW observatories.
\end{abstract}
\maketitle

\section{Introduction}
The origin of neutrino masses remains one of the long-standing puzzles in high-energy physics~\cite{Super-Kamiokande:1998kpq}.
In addition to this, a multitude of independent observations points to the existence of dark matter~(DM)~\cite{Bertone:2016nfn,Planck:2018vyg}, potentially composed of new particles beyond the Standard Model~(SM)~\cite{Bertone:2004pz,Feng:2010gw}.
One appealing theoretical solution to both problems is the introduction of sterile right-handed neutrinos~(RHNs), enabling neutrino mass generation via the seesaw mechanism~\cite{Minkowski:1977sc,Yanagida:1979as,Gell-Mann:1979vob,Mohapatra:1979ia}.
In minimal seesaw scenarios, sterile neutrinos couple to the SM through their mixing with active neutrinos and can constitute DM if the mixing is sufficiently small~\cite{Dodelson:1993je,Asaka:2005pn,Asaka:2005an,Boyarsky:2009ix,Abazajian:2012ys,Drewes:2016upu,Boyarsky:2018tvu}.

This naturally raises two important questions: how could sterile neutrinos have been produced in the early Universe to yield the correct relic abundance, and how can their existence be probed experimentally? Both are controlled by the active-sterile mixing angle. While laboratory searches typically rely on a sizable mixing, cosmology and astrophysics bound it from above.
The mixing must be small enough to avoid overproduction via active-sterile oscillations~\cite{Dodelson:1993je}, and, more stringently, to evade X-ray constraints, which exclude the mixing required for oscillation-based production alone~\cite{Boyarsky:2018tvu,Dessert:2018qih,Roach:2022lgo}.
Motivated by this tension, we explore a novel production mechanism that is independent of the mixing angle. Remarkably, the associated phase transition~(PT) also predicts a stochastic gravitational-wave background~(SGWB)~\cite{Caprini:2018mtu}, establishing a connection between DM and future gravitational wave~(GW) searches.
Especially in light of recent strong evidence for a SGWB from pulsar timing arrays~\cite{NANOGrav:2023ctt,NANOGrav:2023gor,NANOGrav:2023hde,NANOGrav:2023hfp,NANOGrav:2023hvm,NANOGrav:2023icp,NANOGrav:2023tcn,NANOGrav:2023pdq,Antoniadis:2023aac,Antoniadis:2023lym,Antoniadis:2023ott,Antoniadis:2023puu,Antoniadis:2023xlr,Smarra:2023ljf}, GWs are regarded as a promising avenue for new physics searches.
Freely streaming through the Universe, GWs of cosmological origin carry crucial information about the state of the Universe at extremely high temperatures, i.e., at very early times.

A prominent class of beyond-the-Standard-Model~(BSM) theories that can generate sizable GWs in the early Universe are classically conformal~(CC) SM extensions~\cite{Meissner:2006zh,Foot:2007iy,Espinosa:2008kw,Iso:2009ss,Iso:2009nw,Iso:2012jn,Farzinnia:2013pga,Englert:2013gz,Hashimoto:2013hta,Khoze:2014xha,Jinno:2016knw,Kubo:2016kpb,Marzola:2017jzl,Iso:2017uuu,Marzo:2018nov,Aoki:2019mlt,Prokopec:2018tnq,Ellis:2020nnr,Wang:2020jrd,Bodeker:2021mcj,Kierkla:2022odc,Sagunski:2023ynd,Kierkla:2023von,Kierkla:2025qyz,Goncalves:2024lrk,Goncalves:2025uwh,Balaji:2025tun,Balan:2025uke,Rescigno:2025ong,Kulejewski:2026rlb}.
In this work, we consider the CC $\mathrm{SM} \times \UBL$ model~\cite{Iso:2009ss}, where the baryon minus lepton number symmetry of the SM is gauged.
The absence of tree-level mass terms provides an elegant mechanism to dynamically generate the SM Higgs mass term via dimensional transmutation.
This significantly delays electroweak symmetry breaking~(EWSB) and modifies the cosmic thermal history by a period of supercooling that ends via a first-order phase transition~(FOPT). This transition can generate an SGWB within the reach of future observatories such as the Laser Interferometer Space Antenna~(LISA)~\cite{2017arXiv170200786A,LISACosmologyWorkingGroup:2022jok}.

Apart from a $\UBL$ symmetry-breaking scalar field, the model contains a $Z'$ gauge boson and three RHNs that are required to cancel gauge anomalies~\cite{Montero:2007cd}; the lightest sterile neutrino serves as our DM candidate.
Employing high-temperature dimensional reduction~(DR)~\cite{Appelquist:1981vg,Farakos:1994kx,Kajantie:1995dw,Braaten:1995cm} at next-to-leading order~(NLO), we study the $\UBL$-electroweak PT, the associated production of GWs, and the subsequent reheating process.
Since any preexisting sterile-neutrino abundance is diluted away during the phase of supercooling, we investigate their freeze-in production after reheating through $Z'$-mediated interactions with the thermal bath~\cite{Khalil:2008kp,Biswas:2016bfo,Heeba:2019jho,Okada:2020cue,Okada:2021nwo,Iwamoto:2021fup,Eijima:2022dec,Seto:2024lik}.
To this end, we numerically solve the relevant Boltzmann equation and compute the present-day abundance from the resulting freeze-in yield.
Our main results are:
\begin{itemize}
    \item For large $Z'$ masses and small gauge couplings, reheating is slow compared to the Hubble rate. This lowers the temperature after the PT, i.e. $\TRH~\ll~\MZPrime$, and suppresses the efficiency of $Z'$-mediated interactions.
    
    \item A small production efficiency allows for the correct freeze-in sterile neutrino abundance to constitute DM. This holds for sterile-neutrino masses $\MN \sim\mathcal{O}(\mathrm{keV}-\mathrm{MeV})$, $Z'$ masses $\MZPrime \sim \mathcal{O}(10^5 - 10^7)\GeV$, and moderate gauge couplings $\gbl~\sim~\mathcal{O}(10^{-2}~-~10^{-1})$.
    
    \item While the model generally produces a strong SGWB reaches in the sensitivity regions of LISA, DECIGO~\cite{Seto:2001qf,Sato:2017dkf,Kawamura:2020pcg}, and BBO~\cite{Crowder:2005nr}, the overlap with the DM-consistent parameter space is limited.
\end{itemize}
In sec.~\ref{sec:model}, we introduce the model, before outlining its impact on the cosmic thermal history in sec.~\ref{sec:supercooled_universe}.
Details on the production of sterile neutrinos are given in sec.~\ref{sec:sterile_neutrinos}, and our results are presented in sec.~\ref{sec:results}.

\section{Model}\label{sec:model}
In this section, we introduce the field content of the CC $\UBL$ model, outline the dynamical generation of the electroweak scale, and construct the NLO finite-temperature effective potential.
\\
\textbf{Field content.}
In the model we consider, the $\BminL$ (``baryon minus lepton number'') symmetry of the SM is promoted to a gauge symmetry, i.e., the underlying gauge group reads $\SUThreec \times \SUTwoL \times \UOneY \times \UBL$~\cite{Iso:2009nw,Iso:2009ss}.
Besides the $Z'$ gauge boson associated with the new gauge group, the model contains a complex scalar field $\Phi = (\varphi + iG)/\sqrt{2}$ which carries $\BminL$ charge $+2$ and transforms as a singlet under the SM gauge group. 
Furthermore, three RHNs $\NRi$, $i\in \{1,2,3\}$, are introduced to cancel gauge and gravitational anomalies~\cite{Montero:2007cd}. 

The model is characterized by scale invariance at the classical level, i.e., the gauge-invariant tree-level scalar potential reads
\begin{equation} \label{eq:Vtree}
    \Vtree = \lamh (H^\dagger H)^2 + \lamphi (\Phi^\dagger\Phi)^2 - \lamp (\Phi^\dagger\Phi)(H^\dagger H) \, ,
\end{equation}
where $H$ is the SM Higgs doublet. 
In the absence of mass terms, symmetry breaking proceeds in two steps. 
First, $\UBL$ symmetry breaking is induced by radiative corrections~\cite{Coleman:1973jx}. 
The vacuum expectation value~(vev) of $\varphi$ can be expressed as 
\begin{equation}\label{eq:scalar_vev_zeroT}
    v_{\varphi,0} = \frac{M_\rmii{$Z^\prime$}}{2\gbl} \, ,
\end{equation}
where $\MZPrime$ is the physical mass of the $Z'$ gauge boson.
In the second step, the portal coupling induces EWSB, yielding
\begin{equation}
    M_{h}^2 = \lamp v_{\varphi,0}^2 \,, \quad \mathrm{and}\quad M_h \simeq 125\,\GeV \,,
\end{equation}
with $M_h$ being the physical Higgs mass.
Experimental $Z'$ searches~\cite{ATLAS:2017fih,Escudero:2018fwn,Ilten:2018crw} limit the available parameter space from below, $M_\rmii{Z'}~\gtrsim~\mathcal{O}(\mathrm{TeV})$, such that $v_{\varphi,0} \gg v_h \approx 246\,\GeV$. 

Apart from the portal term in eq.~\eqref{eq:Vtree}, the $\BminL$ sector couples to the SM via kinetic  mixing between the $U(1)_\rmii{Y}$ and $\UBL$ gauge fields.
The coupling strength is characterized by the kinetic mixing parameter $\tilde{g}$.
Note that even if we set $\tilde{g} = 0$ at some characteristic scale, a nonzero value is generated by the renormalization group~(RG) flow.
To minimize its impact on the PT dynamics, we set $\tilde{g}(\mu = \MZ) = 0$ at the electroweak scale; see~\cite{Schmitt:2024pby} for information on how to fix the remaining input parameters.

The interactions of the RHNs are governed via
\begin{equation}\label{eq:seesaw_lagrangian}
\mathcal{L}_{N} = -Y_\rmii{$D$}^{ij} \bar{N}_\rmii{R}^i \tilde{H}^\dagger l_\rmii{L}^j - \frac{1}{2} Y_\rmii{$N$}^i \Phi \bar{N}_\rmii{R}^{ic} \NRi + \mathrm{h.c.} \, .
\end{equation}
Here, $\tilde{H}=i\sigma_2H^*$, and $l_\rmii{L}^j$ denote the SM lepton doublets. After $\UBL$ and electroweak symmetry breaking, the first term induces Dirac masses mixing active and right-handed neutrinos, while the second term generates Majorana masses $\MN$ for the RHNs.
For sufficiently heavy RHNs, the active neutrinos obtain Majorana masses via the seesaw mechanism.
We assume the mixing between active and sterile neutrinos to be so small that the lightest sterile neutrino $N_\rmii{R}^1$ is stable, making it a suitable candidate to constitute DM.
For sufficiently small Yukawa couplings, the dominant production channel for $N_\rmii{R}^1$ is $Z'$-mediated scattering of SM fermions.
We will see that this production mechanism, in combination with the $\UBL$ PT dynamics, opens up a large parameter space for sterile neutrino DM.
\\
\textbf{Thermal effective potential.}
To study the dynamics of the $\UBL$ PT in the early Universe, we first need to construct the finite-temperature effective potential $\Veff(\varphi,T)$.
Note that for $v_{\varphi,0} \gg v_h$, the first step of the transition is well approximated by restricting the analysis to the $\varphi$-direction in field space~\cite{Prokopec:2018tnq}.

To compute $\Veff(\varphi,T)$, we employ high-temperature~(HT) DR~\cite{Farakos:1994kx,Kajantie:1995dw,Braaten:1995cm,Andersen:2004fp,Schicho:2021gca}.
This effective field theory~(EFT) approach employs the HT scale hierarchy~\cite{Gould:2021oba}
\begin{equation}\label{eq:scale_hierarchy}
    \underbrace{\pi T}_{=\mathrm{hard}} \gg \underbrace{g T}_{=\mathrm{soft}} \gg \underbrace{g^2 T}_{=\mathrm{ultrasoft}} \, ,
\end{equation}
where $g$ is the gauge coupling of the respective theory.
While non-zero Matsubara modes live on the hard scale, the soft scale is characterized by the Debye mass of longitudinal gauge boson modes, and the non-perturbative ultrasoft scale is associated to non-Abelian magnetostatic fields~\cite{Linde:1980ts}. 
Systematically integrating out hard modes yields a three-dimensional~(3d), bosonic infrared theory for the transitioning soft Matsubara zero-mode.
In the effective theory thermal resummation is automatically incorporated, as the model parameters receive thermal corrections that extend the regime where the loop expansion is valid.
This allows to systematically include higher loop orders, the lack of which induces a significant RG scale dependence in the conventional, one-loop Daisy-resummed approach~\cite{Croon:2020cgk,Lewicki:2024xan,Kierkla:2026bnm}.

To obtain the soft-scale matching relations and $\Veff$ at $\mathcal{O}(\gbl^4)$, we employ the \texttt{DRalgo} software (v1.2)~\cite{Ekstedt:2022bff}; see \cite{Kierkla:2023von,Kierkla:2025qyz,Kierkla:2025vwp,Christiansen:2025xhv,Kierkla:2026bnm,Bernardo:2026tki,Puchades-Ibanez:2026ksh,Tasillo:2026bgp} for previous applications of DR to supercooled PTs.
We include all gauge interactions, but neglect the SM Yukawa couplings except for the top quark.
Furthermore, we do not include corrections from sterile-neutrino Yukawa interactions, an approximation that is justified unless the mass of the heaviest state $N_\rmii{R}^3$ is tuned to be close to $\MZPrime$.
Lastly, to simplify the EFT, we do not consider corrections from the kinetic mixing parameter between the $U(1)$ gauge fields, since we find $\tilde{g} \ll \gbl, g_1$, with $g_1$ being the $U(1)_\rmii{Y}$ gauge coupling, at all relevant energy scales.
The relevant part of the soft-scale action then reads
\begin{widetext}
\begin{equation}
\begin{split}
    S_3^\rmi{soft} = \int d^3x \Biggl( 
    \frac{1}{4} B_{ij} B_{ij} 
    &+ \frac{1}{4} Z'_{ij} Z'_{ij} 
    + |D_i B_0|^2
    + |D_i Z'_0|^2
    + |D_i \Phi|^2
    + V^\rmii{EFT}(\Phi,T)
    + \frac{\mD^2}{2} (Z'_0)^2 
    + \frac{(\mD')^2}{2} B_0^2 \\
    &+ \frac{\mDTilde^2}{2} Z'_0 B_0
    + h_3 \Phi^\dagger \Phi (Z'_0)^2 
    + \hThreePrime \Phi^\dagger \Phi B_0^2
    + \hThreeTilde \Phi^\dagger \Phi Z'_0 B_0 + \kappa_3 (Z'_0)^4 + \kappa_3' B_0^4
    \Biggr)\, .
\end{split}
\end{equation}
\end{widetext}
Here, all fields live in 3d. The scalar field has mass dimension $[\Phi_3]=1/2$, and the real component is denoted by $\varphi_3$. 
We suppress the field subscript $3$ and write $\Phi$ and $\varphi$ for the 3d fields.
$B_{ij}$ and $Z'_{ij}$ are the 3d field strength tensors of the $\UOneY$ and $\UBL$ sectors, respectively.
The temporal gauge fields are written as $B_0$, $Z'_0$, with corresponding Debye masses $\mD^2$, $(\mDPrime)^2$, and the off-diagonal coefficient $\mDTilde^2$.
Couplings between the scalar $\Phi$ and temporal gauge fields are parametrized by $h_3$, $\hThreePrime$, and $\hThreeTilde$.
Quartic self-interactions of $B_0$ and $Z'_0$ are denoted by $\kappa_3'$ and $\kappa_3$.

In 3d, the leading-order~(LO) potential in the real $\varphi$ direction is
\begin{equation}\label{eq:V_LO_3d}
\begin{split}
    V_\rmii{LO}^\rmii{EFT}(\varphi, T) = \frac{1}{2} \mPhiThree^2 \varphi^2 
    &+ \frac{1}{4}  \lamphiThree \varphi^4 \\
    &- \frac{2 \mZPrime^3 +  \mZPrimeZero^3 + \mBZero^3}{12\pi} \, .
\end{split}
\end{equation}
Note that the temperature dependence is fully carried by the EFT parameters, which we denote by the subscript $3$:
\begin{align}\label{eq:scalar_thermal_mass_LO}
    \mPhiThree^2 &= \frac{T^2}{12} (4 \lamphi + 12 \gbl^2 - 2 \lamp) + (\mathrm{2\text{-}loop}) \, , \\
    \lamphiThree &= \frac{T}{(4\pi)^2} \biggr[(4\pi)^2 \lamphi + 32 \gbl^4 \\
    &\phantom{=} + L_b\left(-\lamp^2 - 10 \lamphi^2 + 24 \gbl^2 \lamphi - 48\gbl^4\right)\biggr] \, .\nonumber
\end{align}
Here, $L_b \equiv 2 \ln(\mu/T) - 2 \big(\ln(4\pi) - \gamma_\rmii{E} \big)$, where $\gamma_\rmii{E}$ is the Euler-Mascheroni constant, with $\mu = \pi T$ being the EFT matching scale~(see below).
The mass eigenvalues for the temporal gauge fields in eq.~\eqref{eq:V_LO_3d} are obtained by diagonalizing the mass matrix
\begin{equation}
    M_{ij} = \begin{pmatrix}
    m_{11}^2 &m_{12}^2 \\
    m_{21}^2 &m_{22}^2 
    \end{pmatrix}\, ,
\end{equation}
with
\begin{align}
    m_{11}^2 &= \mD^2 +\frac{1}{2}h_3 \varphi^2 \,,\\
    m_{12}^2 = m_{21}^2 &= \mDTilde^2 +\frac{1}{2}  \hThreeTilde\varphi^2\,, \\
    m_{22}^2 &= (\mDPrime)^2 +\frac{1}{2} \hThreePrime\varphi^2 \,.
\end{align}
This yields
\begin{align}
    \mZPrimeZero^2
    &= \frac{1}{2} \Biggl[
    m_{11}^2 + m_{22}^2 + \sqrt{
    \left(
    m_{11}^2 - m_{22}^2 
    \right)^2 + 4 m_{12}^4}
    \Biggr] \,, \\
    \mBZero^2
    &= \frac{1}{2} \Biggl[
    m_{11}^2 + m_{22}^2 - \sqrt{
    \left(
    m_{11}^2 - m_{22}^2 
    \right)^2 + 4 m_{12}^4}
    \Biggr] \,. 
\end{align}
Furthermore, the spatial $\UBL$ gauge fields receive a field-dependent mass
\begin{align}\label{eq:gauge_masses}
     \mZPrime^{2} &=
        4 \gBLThree^2 \varphi^2\,.  
\end{align}
The NLO part of the effective potential is given by
\begin{widetext}
\begin{equation}
\begin{split}
    V_\rmii{NLO}^\rmii{EFT}(\varphi, T) &= -\frac{1}{(4\pi)^2}  \Biggl[
    \frac{1}{8} h_3^2 \varphi^2 \left(1 + \ln(\frac{\mu_3^2}{4 \mZPrimeZero^2
    }) \right)
    + \frac{1}{8} (h_3')^2 \varphi^2 \left(1 + \ln(\frac{\mu_3^2}{4 \mBZero^2
    }) \right)
    \\
    &\phantom{= -\frac{1}{(4\pi)^2}  \Biggl[
    \frac{1}{8} h_3^2 \varphi^2 (1-} + 16\gBLThree^4 \varphi^2 \left(1 + \ln(\frac{\mu_3^2}{4\mZPrime^2}) \right)
    -\frac{\kappa_3}{8} \mZPrimeZero^2 -\frac{\kappa_3'}{8} \mBZero^2
    \Biggr]  \, .
\end{split}
\end{equation}
\end{widetext}
Here, $\mu_3$ denotes the 3d RG scale generated at the two-loop level, which we set to $\mu_3 = T$.
For the full expressions of all matching relations we refer to appendix~\ref{app:matching}.

It has been shown that for $\gbl \lesssim 0.25$ at the input scale $\mu = \MZPrime$, the $\UBL$ PT does not complete as the temperature approaches the quantum chromodynamics~(QCD) scale~\cite{Iso:2017uuu,Marzo:2018nov,Ellis:2020nnr}.
Then quark condensation takes place at a lower temperature than for physical quark masses, e.g., $\Tqcd \sim 85\,\MeV$ for six massless flavors according to~\cite{Braun:2006jd}.\footnote{Note that the order of the QCD PT in the chiral limit is a longstanding puzzle~\cite{Pisarski:1983ms,Brown:1990ev,Cuteri:2021ikv}, but it has no impact on our results because the $\UBL$ PT takes place at temperatures much below $\Tqcd$~(see fig.~\ref{fig:Tp_betaH_benchmark}).}
Yukawa interactions $\sum_i y_i \langle q_i \bar{q}_i\rangle h/\sqrt{2}$ generate a term linear in the Higgs field, which induces a non-trivial minimum in the Higgs potential~\cite{vonHarling:2017yew,Iso:2017uuu,Sagunski:2023ynd}, 
\begin{equation}
    \vhqcd = \biggl[-\frac{y_t}{\sqrt{2}\lamh} \langle t\bar{t}\rangle \biggr]^\frac{1}{3}
    \, .
\end{equation}
The cosmic QCD transition thus triggers EWSB. 
In the absence of lattice studies of the combined QCD-electroweak PT, we follow previous literature and set $\vhqcd = 100\,\MeV$.
The QCD-sourced vev breaks classical scale invariance, generating an additional term in the effective potential through the portal coupling,
\begin{equation}\label{eq:QCD_induced_portal}
    V^\rmii{EFT}_\rmii{QCD}(\varphi,T) = -\frac{\lampThree}{4} (\vhqcdThree)^2 \varphi^2 \, ,
\end{equation}
where $\vhqcdThree = \vhqcd /\sqrt{T}$.
This amounts to a negative mass squared $m_{\rmii{QCD},3}^2 = -\lampThree (\vhqcdThree)^2/2$, counteracting the positive thermal mass term and accelerating the transition.\footnote{A QCD-induced non-trivial minimum in the Higgs potential can alter the mass eigenvalues~\eqref{eq:gauge_masses}. However, since the Higgs-dependent contributions are suppressed by $\lamp \sim (v_h/v_{\varphi,0})^2$ with $v_{\varphi,0} \gg v_h$, we can safely neglect these effects to simplify the EFT.}
Consequently, a temperature emerges where the thermal mass is balanced by the QCD contribution at $\gbl^2 T^2 \sim |m_{\rmii{QCD},3}^2|$, such that the thermal barrier vanishes~\cite{Schmitt:2024pby}.
The total effective potential then reads
\begin{widetext}
\begin{equation} \label{eq:full_EFT_potential}
    V^\rmii{EFT}(\varphi,T) = 
    \begin{cases}
    V_\rmii{LO}^\rmii{EFT}(\varphi, T) + V_\rmii{NLO}^\rmii{EFT}(\varphi, T) &\mathrm{if}\;T > T_\rmii{QCD}\,, \\
    V_\rmii{LO}^\rmii{EFT}(\varphi, T) + V_\rmii{NLO}^\rmii{EFT}(\varphi, T) + V^\rmii{EFT}_\rmii{QCD}(\varphi,T) &\mathrm{if}\;T < T_\rmii{QCD}\,.
    \end{cases}
\end{equation}
\end{widetext}

It is known that CC models induce significant periods of supercooling in the early Universe, such that the temperature at which the PT occurs is well below the symmetry-breaking scale characterized by the scalar vev~\eqref{eq:scalar_vev_zeroT}.
Then, field-dependent masses become large around the true minimum and the HT approximation breaks down.
While the tunneling scale is characterized by the position of the thermal barrier which sits at small field values where the HT limit is valid,\footnote{We have checked this numerically.} quantities such as the latent heat require access to the entire field space, e.g., an interpolation between the low-$T$~(LT) and HT regimes.
To this end, we follow the treatment of~\cite{Kierkla:2025qyz} and employ the unresummed, RG-improved, one-loop effective potential
\begin{equation}
    \VeffLT(\varphi,T) = \Vtree(\varphi) + \Vcw(\varphi) + \VT(\varphi,T) \, ,  
\end{equation}
at large field values,\footnote{See ref.~\cite{Schmitt:2024pby} for the explicit expressions.} choosing $\mu = \mZPrime(\varphi)$ and keeping the full thermal integrals.
To compute the bubble dynamics, on the other hand, we employ eq.~\eqref{eq:full_EFT_potential} with the relevant scale given by the hard Matsubara modes, $\mu = \pi T$, such that
\begin{equation}
    \Veff(\varphi,T) = \begin{cases}
    T \VEFT(\varphi,T) \, , &\mathrm{HT~regime}\,,\\
    \VeffLT(\varphi,T) \,, &\mathrm{LT~regime}\,.
    \end{cases}
\end{equation}
Hence, we effectively set
\begin{equation}
    \mu(\varphi,T) = \max \left\{\mZPrime(\varphi), \pi T\right\} \, .
\end{equation}
Note, however, that we freeze the running of the couplings for $\mu < \Lambda_\rmii{QCD}$.
Below the confinement scale, the strong gauge coupling and top-Yukawa coupling become non-perturbatively large, which affects the running of the other model parameters via the $\beta$-functions~\cite{Khoze:2014xha}.
While this is a practical solution to the problem, a more sophisticated approach would require lattice computations, which is beyond the scope of this work.

\section{Supercooled Universe}\label{sec:supercooled_universe}
We are now ready to study the thermal history of the Universe. 
In the following, we calculate the $\UBL$ PT dynamics and analyze the associated generation of GWs. 
We further compute the reheating temperature depending on the dominant source of GWs, which then sets the initial condition for sterile-neutrino production.

\subsection{Phase transition dynamics}
First, we introduce the relevant temperature scales that govern the dynamics of a supercooled FOPT. 
\\
\textbf{Critical temperature $\Tc$.} We start from a high temperature in the unbroken phase. 
As the Universe cools down, the effective potential develops a second minimum at nonzero $\varphi$. 
At the critical temperature $\Tc$, the two minima become degenerate, i.e.,
\begin{equation}
    \Veff(0,\Tc) = \Veff(v_\varphi,\Tc) \, .
\end{equation}
Below $\Tc$, it becomes possible for the scalar field to tunnel to the new minimum.
\\
\textbf{Onset of thermal inflation $\Ti$.} Since the $\UBL$ PT 
can be significantly supercooled to temperatures well below $\Tc$, the free-energy density eventually becomes comparable to the radiation energy density, while $\varphi$ remains trapped at the origin.
This induces a period of thermal inflation which begins when 
\begin{equation}
    \Veff(0,0) = \frac{\pi^2}{30} g_{\star,\epsilon} T_i^4 \, ,
\end{equation}
where $\Veff(0,0)$ denotes the potential energy of the false vacuum, and $g_{\star,\epsilon}$ is the effective number of relativistic degrees of freedom.
Then, the Hubble parameter becomes approximately constant,
\begin{equation}\label{eq:hubble_supercooling}
    H = \left(\frac{\rho_\mathrm{tot}}{3\MPl^2} \right)^\frac{1}{2} \approx \left(\frac{\Veff(0,0)}{3\MPl^2}\right)^\frac{1}{2} \, ,
\end{equation}
and thermal inflation continues until the PT occurs. 
\\
\textbf{Nucleation temperature $T_n$.}  
The decay rate of the false vacuum via bubble nucleation is~\cite{Coleman:1977py,Linde:1980tt,Linde:1981zj}
\begin{equation}
    \Gamma(T) = A_\rmi{dyn} A_\rmi{stat} \exp\left(-S_3\right) \, ,
\end{equation}
where we approximate the dynamical prefactor as $A_\rmi{dyn} \approx T$~\cite{Linde:1981zj}.
The statistical prefactor can be computed using fluctuation determinants.
This is beyond the scope of this work; instead we set $A_\rmi{stat} \approx T^3$, which is a reasonable approximation for conformal models~\cite{Kierkla:2025qyz}.

The Euclidean bounce action $S_3$~\cite{Coleman:1977py,Callan:1977pt} can be decomposed as~\cite{Kierkla:2023von}
\begin{equation}\label{eq:action_decomposition}
    S_3 = S_3^\rmii{LO} + S_3^\rmii{NLO} \, ,
\end{equation}
where the LO contribution reads
\begin{equation}
    S_3^\rmii{LO} \left[\varphi\right] = 4\pi \int {\rm d}r r^2 \left[\frac{1}{2} \left(\frac{{\rm d}\varphi}{{\rm d}r} \right)^2 + V_\rmii{LO}^\rmii{EFT}(\varphi,T)\right] \, .
\end{equation}
Here, $V_\rmii{LO}^\rmii{EFT}$ also contains the QCD-sourced contribution~\eqref{eq:QCD_induced_portal} when $T < \Tqcd$. 
The NLO contribution includes both higher-order terms in the effective potential and corrections of the kinetic term, captured in the field renormalization factor~$Z(\varphi)$ \cite{Bodeker:1993kj}:
\begin{equation}
    S_3^\rmii{NLO} \left[\varphi\right] = 4\pi \int {\rm d}r r^2 \left[\frac{1}{2} Z(\varphi) \left(\frac{{\rm d}\varphi}{{\rm d}r} \right)^2 + V_\rmii{NLO}^\rmii{EFT} (\varphi,T)\right] \, .
\end{equation}
We compute the $Z$-factor via \texttt{DRalgo}~\cite{Ekstedt:2022bff}, which yields
\begin{equation}
    Z(\varphi) = \frac{1}{24\pi} \left(-22  \frac{\gBLThree}{\varphi} +
    \frac{1}{8}\varphi^2 \frac{2 (\hThreePrime)^2 + h_3^2}{\mZPrimeZero^3}\right) \, .
\end{equation}
The action~\eqref{eq:action_decomposition} is evaluated for the field configuration that solves the LO $O(3)$-symmetric bounce equation 
\begin{equation}\label{eq:bounce_eq}
    \frac{\diff^2\varphi}{\diff r^2} + \frac{2}{r} \frac{\diff\varphi}{\diff r} = \frac{\diff V_\rmii{LO}^\rmii{EFT} (\varphi,T)}{\diff \varphi} \, .
\end{equation}
We use a modified version of {\tt CosmoTransitions}~\cite{Wainwright:2011kj} to solve eq.~\eqref{eq:bounce_eq} numerically. 
The nucleation temperature is then given by the temperature where one bubble has nucleated per Hubble patch~\cite{Linde:1980tt,Linde:1981zj},
\begin{equation}
    N(T_n) = 1 = \int_{T_n}^{T_c}\frac{{\rm d}T}{T} \frac{\Gamma(T)}{H(T)^4} \, .
\end{equation}
Note that our treatment neglects higher-order corrections to the bubble nucleation rate; see~\cite{Ekstedt:2021kyx,Ekstedt:2022tqk,Hirvonen:2024rfg,Ekstedt:2023sqc,Kierkla:2025qyz,Kierkla:2025vwp}. 
A more detailed study of such effects is relegated to future work.
\\
\textbf{Percolation temperature $\Tp$.} In strongly supercooled PTs, $N(T_n) = 1$ is not a sufficient criterion to determine the completion of the transition.
Instead, the percolation temperature $\Tp$ is introduced, defined via the probability for a point in space to remain in the false vacuum~\cite{Ellis:2018mja}
\begin{equation}
    P = \exp(-I(T))\,,
\end{equation}
where~\cite{1971AdPhy..20..325S,Guth:1979bh,Guth:1981uk}
\begin{equation}
\label{eq:I(T)}
    I(T) = \frac{4\pi}{3} \int_T^{\Tc} \frac{{\rm d} T'}{T'^4} \frac{\Gamma(T')}{H(T')}\biggl(\int_T^{T'}\!{\rm d}\Tilde{T} \frac{v_w}{H(\Tilde{T})}\biggr)^3
    \, .
\end{equation}
Here, $v_w$ denotes the bubble wall velocity that we set to $v_w = 1$, which is a good approximation in the case of strong supercooling~\cite{Ekstedt:2024fyq,vandeVis:2025plm}.
We define $\Tp$ through
\begin{equation}
    I(T_p) = 0.34\,.
\end{equation}
In addition to efficient percolation, we must ensure that the physical volume remaining in the false vacuum decreases despite the cosmic expansion. 
This condition reads~\cite{Turner:1992tz}
\begin{equation}
    \frac{1}{V_f} \frac{\diff V_f}{\diff t} = H(T) \left(3 + T \frac{\diff I(T)}{\diff T}\right) < 0 \, ,
\end{equation}
where $V_f$ is the volume of false vacuum, evaluated at $T = \Tp$.

\subsection{Gravitational-wave production}
FOPTs can generate stochastic GWs through collisions of true-vacuum bubbles, sound waves in the thermal bath, and the development of turbulences.
The associated spectra are determined by a few key parameters which we outline below. Unless stated otherwise, all parameters are evaluated at $\Tp$.
\\
\textbf{Transition strength $\alpha$.} 
This parameter quantifies the amount of free energy released during the transition.
In the case of large supercooling, we have~\cite{Espinosa:2010hh, Caprini:2019egz}
\begin{equation}
    \alpha \simeq \frac{\Delta \Veff(\Tp)}{\rho_r(\Tp)} \, ,
\end{equation}
where $\Delta \Veff$ denotes the energetic difference between the true and false vacua, and $\rho_r$ is the radiation energy density.
\\
\textbf{Inverse timescale $\beta/H$.} 
The speed of a PT relative to the expansion rate of the Universe is characterized by the inverse timescale $\beta$ with~\cite{Turner:1992tz}
\begin{equation}
    \frac{\beta}{H} = T_p \frac{\mathrm{d} S_3}{\mathrm{d} T}\Biggr|_{T=\Tp}\, ,
\end{equation}
where $S_3$ is the dimensionless action~\eqref{eq:action_decomposition}. 
This pa\-ra\-me\-ter is connected to the characteristic bubble radius at collision~\cite{Turner:1992tz,Enqvist:1991xw}, 
\begin{equation}
    R_\star = \left[\Tp^3 \int_{\Tp}^{\Tc} \frac{{\rm d}T'}{T'^4} \frac{\Gamma(T')}{H(T')} e^{-I(T)}\right]^{-\frac{1}{3}} \, .
\end{equation}
For strongly supercooled PTs, the relation between the two quantities reads $\beta \approx 5/R_\star$~\cite{Lewicki:2022pdb}; that is, slower transitions lead to larger bubbles at percolation, and thus to stronger anisotropies. 
\\
\textbf{Efficiency factors.} The efficiency factors $\ksw$ and $\kcol$ determine the fractions of released vacuum energy transferred to the plasma and to the bubble walls, respectively.
These factors provide insights on the dominant source of GWs and the reheating mechanism after the exit from supercooling.
To this end, we need the pressure difference across the bubble wall
\begin{equation}\label{eq:pressure_diff_wall}
    \Delta P = \Delta \Veff(\Tp) - P_{1\to 1} - P_{1 \to N} \, .
\end{equation}
The leading-order term $P_{1\to 1}$ receives contributions from all fields that acquire a mass during the transition, while the NLO contribution $P_{1\to N}$ corresponds to the emission of gauge bosons at the bubble wall \cite{Bodeker:2017cim}.
With the $Z'$ as the dominant source of friction, we have~\cite{Bodeker:2009qy,Bodeker:2017cim,Gouttenoire:2021kjv}  
\begin{align}\label{eq:P_1_to_1}
    P_{1\to 1} &\simeq \nZPrime \frac{\MZPrime^2 \Tp^2}{24} \, ,\\ \label{eq:P_1_to_N}
    P_{1 \to N} &\simeq \gamma \gbl \MZPrime \Tp^3 \log\left(\frac{\MZPrime}{\mu_\rmi{ref}}\right) \, .
\end{align}
Here, $\gamma$ is the Lorentz factor of the bubble wall, while the reference scale is related to the percolation temperature $\mu_\rmi{ref} \sim \Tp$.

Eq.~\eqref{eq:pressure_diff_wall} then determines the $\gamma$ factor corresponding to an equilibrium state between the bubble wall and the plasma. 
Demanding $\Delta P = 0$, where the false vacuum energy is balanced by friction, we have
\begin{equation}
    \gamma_\rmi{eq} = \frac{\Delta \Veff(\Tp) - P_{1\to 1}}{P_{1\to N}/\gamma} \, .
\end{equation}
For strong supercooling, the bubble walls collide before they reach a stationary state. 
In this case, the Lorentz factor increases linearly with the bubble radius~\cite{Gouttenoire:2021kjv},
\begin{equation}
    \tilde{\gamma}_\star \simeq \frac{R}{3 R_0} \, .
\end{equation}
The initial bubble radius is given by~\cite{Ellis:2019oqb}
\begin{equation}
    R_0 = \left(\frac{3 E_{0,V}}{4\pi \Delta \Veff(t=0)}\right)^\frac{1}{3} \, ,
\end{equation}
where $t=0$ corresponds to the time when the critical bubble is nucleated, i.e., the above expression is evaluated at $T_n$.
$E_{0,V} \simeq S_3(T_n)/2$ denotes the potential energy of a nucleated bubble.
Then, the Lorentz factor at percolation reads
\begin{equation}
    \gamma_\star = \min\{\gamma_\rmi{eq}, \tilde{\gamma}_\star\} \, .
\end{equation}
This allows us to compute the efficiency factors $\kappa_\rmi{col}$ and $\kappa_\rmi{sw}$; see \cite{Espinosa:2010hh,Hindmarsh:2013xza,Hindmarsh:2015qta,Lewicki:2022pdb} for the explicit expressions as a function of $\gamma_\rmi{eq}$ and $\tilde{\gamma}_\star$. 
\\
\textbf{GW spectrum.} As will become evident below, only the regime of extreme supercooling, $\alpha \gg 1$, is relevant for the production of sterile neutrino DM.
In this limit, sound waves and bubble collisions source a similar GW spectrum as fluid shells propagate as relativistic shocks~\cite{Lewicki:2022pdb}.
That is, both contributions receive a $(H/\beta)^2$ suppression.
Therefore, we employ the fit template
\begin{equation}
    \begin{split}
    \Omega_{\star,\rmii{GW}} = \biggr({}&\frac{H}{\beta}\biggr)^2 \left(\frac{\alpha}{1+\alpha}\right)^2 \\
    &\times A (a+b)^c \biggl(\frac{f}{f_p} \biggr)^a \biggr[
        b
      + a \biggl(\frac{f}{f_p} \biggr)^\frac{a+b}{c}
    \biggr]^{-c} \, ,
    \end{split}
\end{equation}
with
\begin{equation}\label{eq:GW_peak_freq}
   f_p \approx 0.12 \,\beta \, .
\end{equation}
For the numerical values of $A$, $a$, $b$, and $c$, we refer to~\cite{Lewicki:2022pdb}.

\subsection{Reheating}\label{sec:reheating}
Prior to the $\UBL$ PT, the vacuum energy of the symmetry-breaking field constitutes the major fraction of the total energy density of the Universe.
For a consistent cosmological history, it is crucial to ensure that the false vacuum energy is efficiently transferred back to the plasma.
In addition, this has important consequences for the production of sterile neutrinos after the completion of the PT.

The first possibility to reheat the SM is via interactions between the bubble wall and the plasma.
Specifically, if $\ksw \sim 1$, the bubble wall energy is depleted into the heat bath during bubble expansion.
Assuming efficient thermalization, reheating is fast such that
\begin{equation}
    \TRH \simeq \left(\frac{30}{\pi^2 g_{\star,\epsilon}^\rmi{rh}} \Delta \Veff(\Tp) \right)^\frac{1}{4} \simeq T_i \, .
\end{equation}
Here, $g_{\star,\epsilon}^\rmi{rh}$ denotes the number of relativistic degrees of freedom after the PT. 

Conversely, if $\kcol \sim 1$, bubble wall-plasma interactions are suppressed, such that the false vacuum energy remains in the conformal sector after the PT.
The reheating timescale is then governed by the decay rate of $\varphi \to \mathrm{SM}$.
In the regime we consider, the dominant process is $\varphi \to hh$, with the decay rate given by~\cite{Biswas:2016bfo}
\begin{widetext}
\begin{equation}\label{Gamma_phi_to_hh}
\begin{aligned}
    \Gamma_{\varphi \to hh} =& \frac{g^2_{\varphi \to hh}}{32\pi M_\varphi} \sqrt{1-\frac{4M_h^2}{M^2_\varphi}} \\
    \text{with} \qquad  g_{\varphi \to hh} =& 2 \sin\alpha\cos^2\alpha(\lambda_p-3\lambda_h)v_h - \lambda_pv_\varphi\cos^3\alpha
     -\lambda_pv_h\sin^3\alpha + 2\cos\alpha\sin^2\alpha(\lambda_p-3\lambda_\varphi)v_\varphi.
\end{aligned}     
\end{equation}
\end{widetext}
Here, $\alpha$ is the scalar mixing angle.
The mass of $\varphi$ in the broken phase reads
\begin{equation}\label{scalar_mass_true_vac}
    M_\varphi^2 = \frac{6}{4\pi^2} \gbl^2 \MZPrime^2 \, .
\end{equation}
If its decay rate is small compared to the Hubble para\-meter, the Universe undergoes a matter domination period until decays become efficient,
\begin{equation}\label{eq:BminL:a_star_a_rh}
    H_\rmi{rh} = H_\star \left(\frac{\astar}{\arh}\right)^\frac{3}{2} = \Gamma_{\varphi \to hh} \, ,
\end{equation}
where $H_\star$ is given by eq.~\eqref{eq:hubble_supercooling}, and $a_\star$ is the scale factor at percolation.
Employing the tree-level relations for the portal coupling and vev of $\varphi$, we estimate
\begin{equation}\label{eq:Gamma_over_H_estimate}
    \frac{\Gamma_{\varphi \to hh}}{H_\star} \approx 2\times 10^{-3} \gbl \left(\frac{10^6\GeV}{\MZPrime}\right)^5 \, ,
\end{equation}
which is consistent with~\cite{Ellis:2020nnr}. 
Hence, for small gauge couplings and large $Z'$ masses, a matter domination period is unavoidable.
Note, that for our analysis below we do not employ the estimate~\eqref{eq:Gamma_over_H_estimate}, but determine the length of the matter domination period numerically by RG-evolving the quantities in eq.~\eqref{Gamma_phi_to_hh} to the scale of the physical $\varphi$ mass, $\mu = M_\varphi$.
In the case of a finite reheating period, the reheating temperature reads
\begin{equation}\label{eq:T_rh}
        T_\mathrm{rh} = \left( \frac{90}{\pi^2 g_{\star,\epsilon}}\right)^\frac{1}{4} \sqrt{\MPl \Gamma_{\varphi \to hh}} \, .
\end{equation}

The matter domination period affects the present GW spectrum via the redshift factors. Explicitly, we have~\cite{Kamionkowski:1993fg,Caprini:2018mtu}
\begin{align}\label{eq:freq_redshift}
    &f_0 = 2.6 \times 10^{-8}\, \mathrm{Hz}\, \frac{k_\star}{a H_\mathrm{rh}} \frac{\TRH}{\mathrm{GeV}} \left(\frac{g_{\star,\mathrm{rh}}}{100}\right)^\frac{1}{6} \frac{\astar}{\arh}\,, \\
    &h^2 \Omega_{0,\rmii{GW}} = 1.67\times 10^{-5} \left(\frac{100}{g_{\star,\mathrm{rh}}}\right)^\frac{1}{3} \frac{\astar}{\arh} \Omega_{\star,\rmii{GW}}\,,
\end{align}
where we set $\astar/\arh = 1$ in the case of $\ksw \sim 1$. 
Intriguingly, however, a matter domination period is required to avoid the overproduction of sterile neutrino DM, as we will see below.\footnote{Note that our treatment of reheating neglects the impact of the bubble-induced fluctuations, which can significantly shorten the length of the matter domination period~\cite{Mansour:2026sdx}. This would require a dedicated lattice analysis. However, we expect the impact on our final results to be small, since most of the sterile neutrino DM parameter space is in the regime where bubble nucleation is inefficient and symmetry breaking is driven by classical rolling.}

\section{Sterile neutrino production}\label{sec:sterile_neutrinos}
The CC $\UBL$ model requires three RHNs for anomaly cancellation, hence it offers a well-motivated dark matter candidate. 
In this section, we consider the post-reheating production of the lightest sterile neutrino, $N_\rmii{R}^1 \equiv N$.
At sufficiently high temperatures before $\UBL$ symmetry breaking, the sterile neutrinos can be in thermal equilibrium through interactions mediated by the massless $Z'$, provided their interaction rate exceeds the Hubble expansion rate.
This initial population is completely diluted away during the period of supercooling, when vacuum energy dominates the expansion and the universe experiences an inflationary period, such that $\Omega_\rmii{$N$} \propto (\Tp/\Ti)^4 \ll 1$.

During reheating, sterile neutrinos can also be produced via $\varphi \to NN$ decays.
However, since the decay rate $\Gamma_{\varphi \to \rmii{$NN$}} \ll \Gamma_{\varphi \to hh} \sim H_\rmi{rh}$, this decay channel is inefficient compared to the expansion rate of the Universe.
The resulting sterile neutrino abundance is strongly suppressed, hence insufficient to explain the observed DM relic abundance. 
We have checked that this holds for the entire parameter space we consider.
Therefore, we can safely assume that reheating proceeds predominantly through perturbative decays of the $\UBL$ symmetry-breaking scalar into Higgs bosons, followed by thermalization of the SM fields, leaving behind a negligible sterile neutrino population.

After reheating, we find that sterile neutrinos are produced predominantly through the scattering process 
\begin{equation}
    f\bar f\to Z^{\prime *}\to N N
\end{equation} 
in the parameter space of interest, where $f$~($\bar f$) denotes SM (anti-)fermions.
Neglecting active--sterile neutrino mixing and fermion masses relative to the center-of-mass energy $\sqrt{s}$, the corresponding squared matrix element is~\cite{Biswas:2016bfo}
\begin{equation} \label{eq:matrix_element}
    |\mathcal{M}|^2 = \frac{8}{3}\gbl^4q_f^2n_c \frac{s^2}{(s-\MZPrime^2)^2-(\Gamma_{\rmii{$Z'$}}\MZPrime)^2}\,,
\end{equation}
where $q_f$ denotes the $\BminL$ charge of the SM fermion $f$ and $n_c$ the number of its colors. The width of the $Z'$ is $\Gamma_{\rmii{$Z'$}}=\frac{2}{3}\pi\mZPrime\gbl^2$. The interaction quickly becomes suppressed as the temperature falls far below $\MZPrime$. Therefore, an overproduction of sterile neutrinos is avoided and they remain invisible today.

We study the freeze-in production of a sterile neutrino population after reheating by numerically solving the Boltzmann equation
\begin{equation} \label{eq:Boltzmann}
    \dot{n}_{\rmii{$N$}} + 3H \nN = -\langle\sigma v\rangle(\nN^2-\bar{n}_{\rmii{$N$}}^2)\,,
\end{equation}
where $\bar{n}_{\rmii{$N$}} = \frac{\zeta(3)}{\pi^2}T^3$ is the equilibrium sterile-neutrino number density, with $\zeta$ being the Riemann zeta function. The thermally averaged annihilation cross-section is
\begin{widetext}
\begin{equation}
    \langle\sigma v\rangle = \frac{1}{\bar{n}_{\rmii{$N$}}^2} \int \diff\pi_{f_1}\diff\pi_{f_2}\diff\pi_{\rmii{$N$}_1}\diff\pi_{\rmii{$N$}_2}
    (2\pi)^4\delta^4(p_{\rmii{$N$}_1}+p_{\rmii{$N$}_2}-p_{f_1}-p_{f_2}) |\mathcal{M}|^2 
    \exp\left(-\frac{E_{\rmii{$N$}_1}}{T}\right) \exp\left(-\frac{E_{\rmii{$N$}_2}}{T}\right),
\end{equation}    
\end{widetext}
where $\diff\pi_i = g_i\diff^3\vec{p}_i/(2E_i)$, with $g_i$ being the degrees of freedom of the species $i$ and $E_i = \sqrt{m_i^2+p_i^2}$ the respective energy.
This can be rewritten, analogously to the appendix of ref.~\cite{Konig:2016dzg}, as
\begin{widetext}
\begin{equation}
    \langle \sigma v \rangle = \frac{g_f^2g_{\rmii{$N$}}^2}{8\bar{n}_\rmii{$N$}^2} \int_0^\infty\frac{\diff p_1p_1^2}{E_{\rmii{$N$}_1}}\int_0^\infty\frac{\diff p_2p_2^2}{E_{\rmii{$N$}_2}}
    \int_{-1}^{\cos\theta_\text{max}}\diff\cos\theta \sqrt{1-\frac{4m_f^2}{s}}|\mathcal{M}|^2 
    \exp\left(-\frac{E_{\rmii{$N$}_1}}{T}\right) \exp\left(-\frac{E_{\rmii{$N$}_2}}{T}\right),
\end{equation}        
\end{widetext}
with $\theta$ the angle between the neutrinos and $\cos\theta_\text{max}$ such that the root remains real. 
We solve the angular integral analytically with appropriate substitutions, but the momentum integrals require numerical integration.  
We employ a Monte-Carlo integrator provided by the Python package \texttt{vegas}. 
Particular care must be taken to ensure sufficient numerical precision in the integrand, as finite-precision errors can otherwise lead to catastrophic cancellation in the angular integral.

It is further useful to rewrite eq.~\eqref{eq:Boltzmann} as 
\begin{equation}
    \frac{\diff Y}{\diff x} = -\langle \sigma v \rangle \frac{s(T)}{H x}\left(1+\frac{m_0g'_s}{3xg_s}\right)(Y^2-\bar{Y}^2) \, ,
\end{equation}
with the yield $Y_\rmii{$N$} = \nN/s(T)$, $x = m_0/T$ for a reference mass $m_0$. The entropy density is $s(T) = \frac{2\pi^2}{45} g_{s} T^3$, where $g_s$ is the effective number of relativistic degrees of freedom contributing to entropy and $'$ denotes a derivative with respect to temperature. Coefficients for a fit are provided by ref.~\cite{Wantz:2009it}. We evolve the sterile-neutrino yield from $\TRH$ over one decade in temperature using Python's \texttt{scipy} library. 

From the yield, the present sterile neutrino abundance is obtained through
\begin{equation}\label{eq:sterile_neutrino_abundance_today}
    h^2 \Omega_{\rmii{$N$},0} = \frac{\MN}{\rho_{\rmi{tot},0}/s_0} Y_\rmii{$N$} \, ,
\end{equation}
where $s_0$ is the present entropy density and $\rho_{\rmi{tot},0} = 3 \MPl^2 H_{100}^2$ is the total energy density in the Universe, with $H_{100} = 100 \,\mathrm{km}/(\mathrm{Mpc}\, \mathrm{s})$.
We compare the resulting abundance with the observed DM abundance,  $h^2\Omega_{\rmii{DM},0} = 0.12$~\cite{Planck:2018vyg}.
 
\section{Results}\label{sec:results}
\begin{figure}
    \centering
    \includegraphics[width=\textwidth]{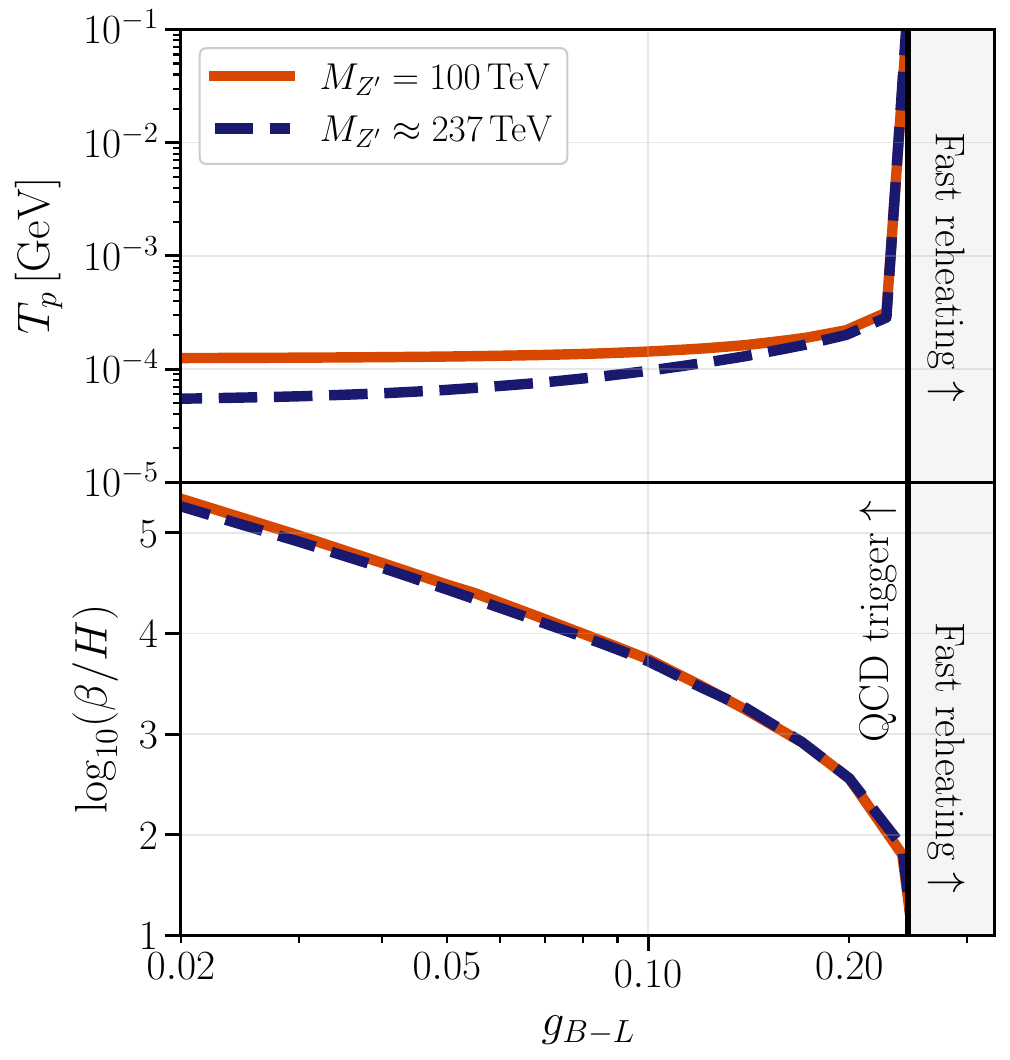}
    \caption{Results of our PT analysis for the benchmarks $\MZPrime \in \{100\,\mathrm{TeV},237\,\mathrm{TeV}\}$. We display the percolation temperature $\Tp$~(upper panel) and the resulting inverse timescale normalized to the Hubble parameter $\log_{10}(\beta/H)$~(lower panel) as a function of the gauge coupling $\gbl$. 
    The percolation temperature rapidly decreases with decreasing 
    $\gbl$.
    This behavior is reflected by the inverse timescale, which quickly grows with decreasing gauge coupling. In the right gray-shaded region, the PT occurs above $\Tqcd$, where sound waves are the dominant GW source and reheating is fast. This regime is irrelevant for sterile neutrino DM.
    }
    \label{fig:Tp_betaH_benchmark}
\end{figure}

In the following, we discuss our results, including the PT dynamics, sterile neutrino DM, and the associated observational prospects.
In all figures, the gauge coupling corresponds to its value at the $Z'$ scale, i.e., $\gbl(\mu = \MZPrime)$.\\
\textbf{Phase transition.} We conduct a scan of the PT dynamics in the relevant part of the $(\MZPrime,\gbl)$ parameter space; that is, small gauge couplings $\gbl \sim \mathcal{O}(10^{-2} - 10^{-1})$ and $Z'$ masses above the electroweak scale, $\MZPrime \sim \mathcal{O}(10^5 -10^7)\,\GeV$. 
Fig.~\ref{fig:Tp_betaH_benchmark} shows the percolation temperature $\Tp$ and inverse timescale $\beta/H$ for $\MZPrime \in \{100\,\TeV,237\,\TeV\}$ as a function of the gauge coupling.
For $\gbl \gtrsim 0.245$, the PT terminates above the QCD scale, i.e., $\Tp \gtrsim \Tqcd$.
This value is largely independent of the $Z'$ mass.
In this regime, the inverse timescale is small, i.e., the PT is slow.
For decreasing $\gbl$, thermal tunneling in the absence of QCD-induced effects becomes increasingly inefficient.
Therefore, $\Tp$ drops rapidly to values close to the temperature where the QCD-induced mass contribution cancels the thermal barrier~(cf.~eq.~\eqref{eq:QCD_induced_portal}).
Quark condensation hence accelerates the $\UBL$ PT.
Consequently, the inverse timescale quickly increases, i.e., the characteristic bubble size shrinks and the resulting GW amplitude is suppressed.
For even smaller $\gbl$, percolation is not efficient before the QCD-induced negative mass term cancels the thermal barrier~\cite{Schmitt:2024pby}.
In this parameter space, $\varphi$ becomes free to roll towards the true vacuum, crossing a concave region of the effective potential.
Then, tachyonic preheating takes place, where scalar long-wavelength fluctuations are exponentially amplified~\cite{Schmitt:2024pby}. 
In this work, however, we focus on the parameter space that features FOPT-induced GW signals.

\begin{figure}
    \centering
    \includegraphics[width=\linewidth]{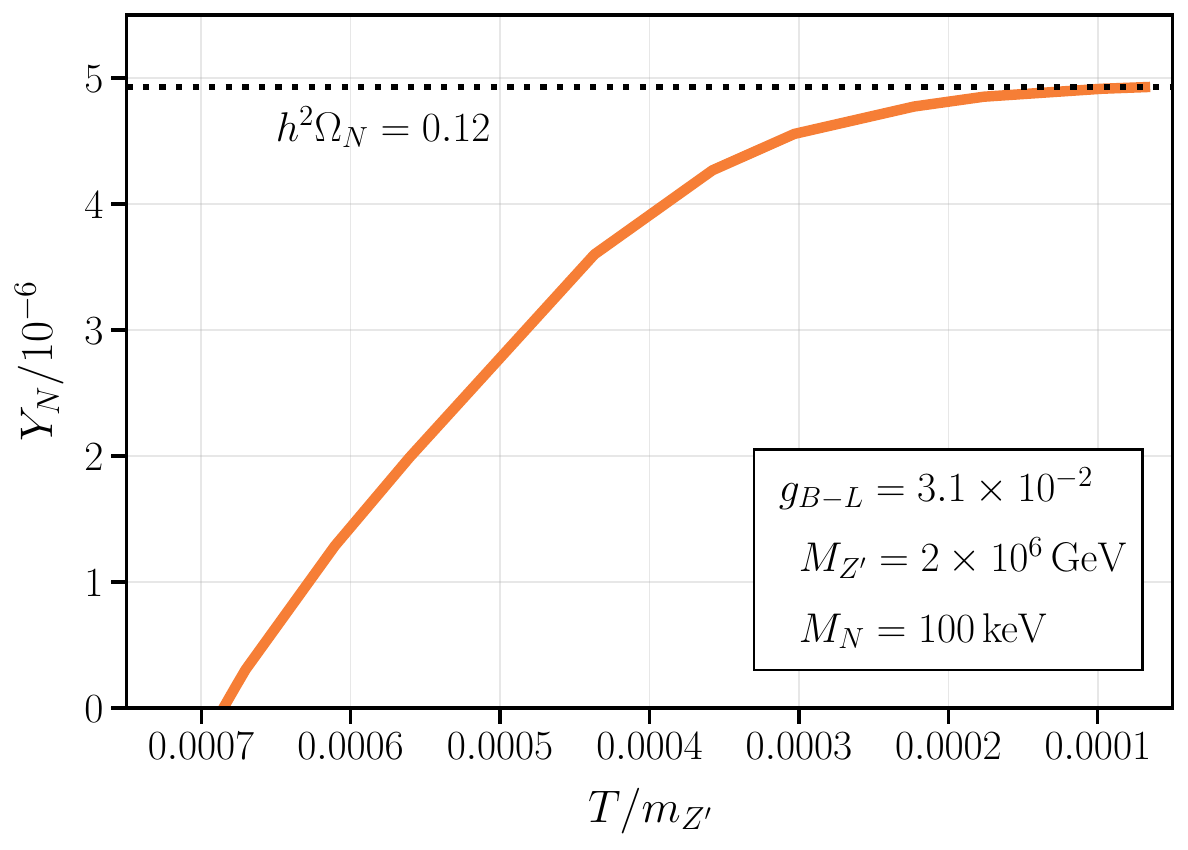}
    \caption{The evolution of the sterile neutrino yield after reheating for the benchmark parameters $\MN=100\,$keV, $\MZPrime=2\times 10^6\,$GeV and $\gbl=0.031$. Starting from a negligible abundance after supercooling, sterile neutrinos are produced via $Z'$-mediated interactions with the plasma, until their abundance freezes in to reproduce the observed DM abundance.}
    \label{fig:neutrino_freeze_in}
\end{figure}

By computing the efficiency factors $\kcol$ and $\ksw$ we determine the reheating mechanism.
Interestingly, we find that the parameter space where $\kcol \sim 1$ largely coincides with the parameter space where the PT becomes QCD-sourced.
This is explained by the sharp drop in $\Tp$ for transitions below $\Tqcd$~(cf.~fig.~\ref{fig:Tp_betaH_benchmark}).
Then, bubble wall friction is suppressed~(cf.~eqs.~\eqref{eq:P_1_to_1} and~\eqref{eq:P_1_to_N}) and the sound wave contribution becomes negligible.
As a slow reheating process is required to obtain the correct DM abundance~(see below), we discard all points that yield $\ksw \sim 1$.\footnote{Note that the parameter space where contributions from sound waves and bubble collisions are comparable is negligible.}
\\
\textbf{Sterile neutrino dark matter.} 
We compute the relic sterile-neutrino abundance by numerically solving eq.~\eqref{eq:Boltzmann} across the $\MZPrime-\gbl$ parameter space.
Fig.~\ref{fig:neutrino_freeze_in} shows an exemplary evolution of the sterile-neutrino yield as a function of the temperature normalized by the $Z'$ mass, $T/\MZPrime$.
Here, we use the benchmark $\gbl = 3.1\times 10^{-2}$, $\MZPrime = 2\times 10^6\,\mathrm{GeV}$, and $\MN = 100\,\mathrm{keV}$.
The corresponding reheating temperature is $\TRH \sim \mathcal{O}(10^{-4}) \MZPrime$, hence production proceeds via off-shell $Z'$ exchange and is suppressed by powers of $\TRH/\MZPrime$.
As a consequence, sterile neutrinos are produced shortly after reheating, until the temperature becomes sufficiently small such that the abundance freezes in and the yield approaches a constant value.
For this particular benchmark, the final yield corresponds to the observed DM abundance, i.e., $h^2 \Omega_{\rmii{$N$},0} = 0.12$.
 
\begin{figure*}
    \centering
    \includegraphics[width=\linewidth]{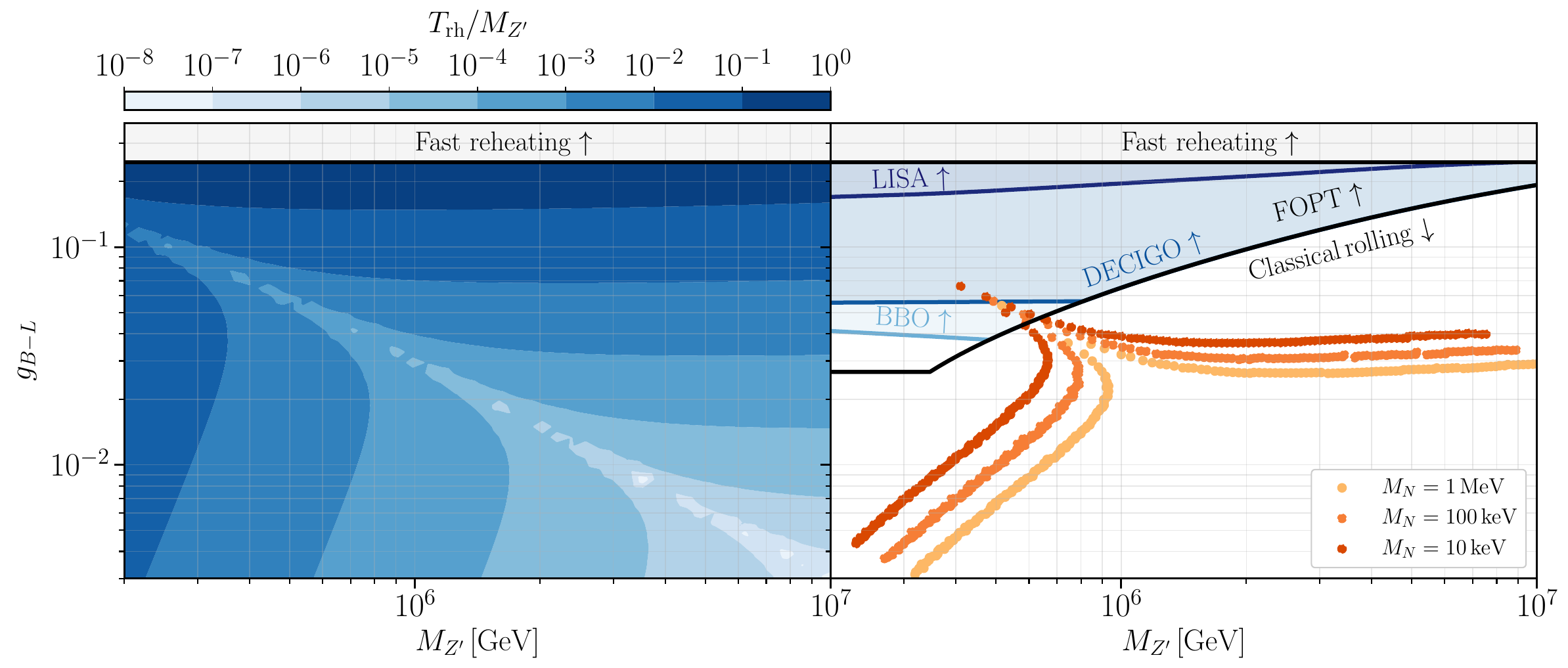}
    \caption{Left: Reheating temperature after the supercooled $\UBL$ PT relative to the $Z'$ mass, $\TRH/\MZPrime$, in the $\MZPrime-\gbl$ parameter space. For large $\MZPrime$ and small $\gbl$, $\TRH$ quickly becomes strongly suppressed~(cf.~eqs.~\eqref{eq:Gamma_over_H_estimate} and~\eqref{eq:T_rh}), reducing the efficiency of sterile neutrino production. Right: Observational prospects for the parameter space consistent with sterile neutrino DM in the CC $\UBL$ SM extension. We show the sensitivity regions of the future observatories LISA, DECIGO, and BBO~(blue). The orange curves show the parameter points that reproduce the correct relic abundance for $\MN\in\{10\,\mathrm{keV},100\,\mathrm{keV},1\,\mathrm{MeV}\}$. The neutrino abundance follows $\TRH$, which controls the efficiency of $Z'$-mediated interactions with the plasma. In the upper gray region, sterile neutrinos are always overproduced due to efficient reheating after the $\UBL$ PT.}
    \label{fig:ScanTandDM_v2}
\end{figure*}

The results of our parameter space scan are shown in fig.~\ref{fig:ScanTandDM_v2}. 
In the left panel, we display the reheating temperature relative to the physical $Z'$ mass, $\TRH/\MZPrime$.
Deviations from the analytic estimates in sec.~\ref{sec:reheating} arise from the RG flow of the model parameters.
Generally, large gauge couplings lead to fast reheating, while $\TRH$ drops with increasing $\MZPrime$ and decreasing $\gbl$.
The scattered orange points in the right panel show the regions in which the predicted sterile-neutrino relic abundance matches the observed DM abundance, $\Omega_{\rmii{$N$},0} = \Omega_\rmii{DM}$.
Here, we employ $\MN\in\{10\,\mathrm{keV}, 100\,\mathrm{keV},1\,\mathrm{MeV}\}$.
From eq.~\eqref{eq:matrix_element}, one might expect that the sterile-neutrino abundance increases strongly with $\gbl$. 
However, the relic abundance is controlled by the strong sensitivity to $\TRH$ rather than by $\gbl$ alone, as this determines whether the production can happen close to the $Z'$-pole.
As a result, the relic sterile-neutrino abundance closely follows $\TRH$. For smaller $\MZPrime$, and hence larger $\TRH$, sterile neutrinos can be overproduced.
Therefore, slow reheating is required to render sterile neutrino production sufficiently inefficient.
This also explains why we exclude the parameter space for $\gbl \gtrsim 0.245$: in this regime, the PT produces sizable sound waves that quickly reheat the thermal bath, leading to DM overproduction.
The relic sterile neutrino abundance is enhanced by $\MN$~(cf.~eq.~\eqref{eq:sterile_neutrino_abundance_today}).
Therefore, larger $\MN$ requires larger $\MZPrime$ or smaller $\gbl$ to achieve the same abundance, which is why the curves shift to the right and down.

Interestingly, we find that sterile neutrinos can account for DM for moderate gauge couplings~$\gbl \sim \mathcal{O}(10^{-2} - 10^{-1})$.
This is distinct from previous findings, which typically require extremely small couplings of $\gbl \sim \mathcal{O}(10^{-10})$ to avoid overproduction~\cite{Biswas:2016bfo,Heeba:2019jho,Okada:2020cue,Okada:2021nwo,Eijima:2022dec,Seto:2024lik}.
In our setup, this is enabled by the strong supercooling, which dilutes the initial sterile-neutrino abundance, and the subsequent suppression of $Z'$-mediated interactions after reheating.\footnote{A similar setup was studied in~\cite{Khalil:2008kp}, which assumes a low reheating temperature after cosmic inflation. Post-supercooling production of $\mathrm{TeV}$-scale vector DM was considered in~\cite{Hambye:2018qjv}.}
\\

\textbf{Observational prospects.} To assess the observational prospects of the GW signals and its correlation with sterile neutrino DM, we compute signal-to-noise ratios at the future observatories LISA~\cite{2017arXiv170200786A,Robson:2018ifk,LISACosmologyWorkingGroup:2022jok}, DECIGO~\cite{Seto:2001qf,Sato:2017dkf,Kawamura:2020pcg}, and BBO~\cite{Crowder:2005nr}; see, e.g., ref.~\cite{Breitbach:2018ddu} for details on the computation. 

The results are shown in the right panel of fig.~\ref{fig:ScanTandDM_v2} in the $\MZPrime - \gbl$ parameter space.
The blue-shaded regions correspond to the sensitivity regions of the respective GW experiments, while the solid black line marks the parameter space where symmetry-breaking is driven by bubble percolation.
As a consequence of the rapid increase of the inverse timescale $\beta/H$ for small gauge couplings~(cf.~fig.~\ref{fig:Tp_betaH_benchmark}), LISA is only sensitive to a small parameter range $\gbl \gtrsim 0.2$.
DECIGO and BBO, however, cover a range of $\gbl \gtrsim 0.06$ and $\gbl \gtrsim 0.04$, respectively.
As discussed previously, obtaining the correct DM abundance requires a strong suppression of $Z'$-mediated interactions, i.e., small $\TRH$ and hence small $\gbl$~(cf.~left panel).
Unfortunately, this is the parameter space where the GW signal from bubble dynamics becomes suppressed.
Therefore, the orange-shaded curves show only minimal overlap with the sensitivity regions of future GW observatories.
However, note that in the no-percolation regime tachyonic preheating takes place, potentially generating a large SGWB from the exponential amplification of unstable scalar fluctuations~\cite{Schmitt:2024pby}.
This mechanism might bring the parameter space that is consistent with DM into the observable window.
Conclusive statements require dedicated lattice simulations which are beyond the scope of this work.

Let us finally comment on the remaining parameter space. 
For small $\MZPrime$ and large $\gbl$, reheating through $\varphi$ decays into Higgs bosons becomes efficient, decreasing the required $\MN$.
Then one quickly approaches the limits on the sterile-neutrino mass from structure-formation observations~\cite{Boyarsky:2018tvu} and the Tremaine-Gunn phase-space constraint~\cite{Tremaine:1979we,Boyarsky:2009ix}, which require DM to be sufficiently cold and limit its phase-space density, respectively, bounding  $\MN$ from below. 

Conversely, for large $\MZPrime$ and small $\gbl$ the slow timescale of $\varphi \to hh$ decays suppresses the reheating temperature, which is constrained by big bang nucleosynthesis~\cite{Cyburt:2015mya}.
In addition, a low $\TRH$ impedes sterile neutrino production via $Z'$ exchange, such that larger $\MN$ is required to reproduce the observed relic abundance~(cf.~eq.~\eqref{eq:sterile_neutrino_abundance_today}).
However, for larger $\MN$ hence increased Yukawa coupling $Y_{\rmii{$N$}}$, the decay rate $\Gamma_{\varphi \to \rmii{$NN$}}$ rises accordingly.
Then, the direct contribution from decays eventually overproduces DM.
For even larger $Y_{\rmii{$N$}}$ our assumption that reheating is dominated by $\varphi \to hh$ decays may break down, and reheating eventually becomes neutrino-driven.
Although this is not a problem per se, a consistent cosmological history then requires sizable couplings between the RHNs and the SM to thermalize the plasma.
As a consequence, the sterile neutrinos become cosmologically unstable, eliminating their potential to constitute DM.
Furthermore, as $\MN \to \MZPrime$, $\UBL$ symmetry breaking is prohibited since fermionic loop contributions enter with a negative sign to the effective potential.
Then, the electroweak symmetry remains unbroken and the cosmological history is inconsistent.
Hence, the viable parameter space is bounded from above by structure formation in the case of efficient reheating, and from below by the overproduction of sterile neutrinos in $\varphi$ decays for strongly suppressed reheating, leaving the band shown in fig.~\ref{fig:ScanTandDM_v2}.

\section{Conclusions}
We have considered the early Universe dynamics of the CC $\UBL$ SM extension, focusing on the lightest RHN as DM candidate.
Due to the absence of mass terms at tree-level, EWSB becomes significantly supercooled.
This induces a period of thermal inflation which dilutes away the initial sterile neutrino abundance.
The modification of the cosmic thermal history terminates through a strong FOPT, breaking both the $\UBL$ and electroweak symmetries. 
Employing high-temperature dimensional reduction, we have studied the PT dynamics and computed the associated GW signal.
To this end, we have largely focused on the parameter space where the percolation temperature $\Tp < \Tqcd$, i.e., the transition is accelerated through quark condensation.
To our knowledge, this constitutes the first consistent NLO analysis of the CC $\UBL$ model.

In the regime of extreme supercooling, reheating proceeds via perturbative decays of the $\UBL$ symmetry-breaking scalar field, leading to a strong suppression of the reheating temperature for large $Z'$ masses.
Assuming a negligible active-sterile neutrino mixing angle, we have computed the post-reheating freeze-in production of RHNs via $Z'$-mediated interactions with the plasma.
The relic abundance is mainly controlled by the ratio $\TRH/\MZPrime$.
Intriguingly, we identify a parameter region around $\gbl \sim \mathcal{O}(10^{-2}-10^{-1})$ where the sterile neutrino can constitute DM~(see~fig.~\ref{fig:ScanTandDM_v2}); this holds for a large range of neutrino masses.
This is distinct from previous works studying a $Z'$-mediated production channel, which often require a tiny gauge coupling of $\gbl \sim 10^{-10}$ to avoid overproduction~\cite{Biswas:2016bfo,Heeba:2019jho,Okada:2020cue,Okada:2021nwo,Eijima:2022dec,Seto:2024lik}.

Lastly, we have correlated the sterile neutrino DM parameter space with the resulting GW signal, focusing on its detection prospects at future observatories.
The PT timescale and therefore the GW amplitude quickly decreases for small $\gbl$ due to the impact of the QCD chiral condensate~(cf.~fig.~\ref{fig:Tp_betaH_benchmark}).
Therefore, only a small part ot the parameter space consistent with sterile neutrino DM lies in the sensitivity region of future experiments; see fig.~\ref{fig:ScanTandDM_v2}.

Let us finally comment on possible extensions of our work.
First, while we have constructed the thermodynamics of the model consistently at NLO, we have neglected higher-order effects on the prefactor of the bubble nucleation rate~\cite{Ekstedt:2021kyx,Ekstedt:2022tqk,Hirvonen:2024rfg,Ekstedt:2023sqc,Kierkla:2025qyz,Kierkla:2025vwp,Kierkla:2026bnm}, as well as higher-dimensional operators in the EFT construction~\cite{Bernardo:2026tki}.
Second, we have assumed a matter-like scaling as the $\UBL$ symmetry-breaking scalar field oscillates about the true minimum during the reheating phase.
In general, deviations from this behavior are expected due to the inhomogeneous field configuration after the PT~\cite{Mansour:2026sdx}.
A modified reheating temperature would shift the sterile neutrino abundance and GW peak frequency and amplitude accordingly.
This affects, in particular, the DM parameter space that overlaps with a strong FOPT.
Furthermore, while we have demonstrated that CC SM extensions can successfully produce DM, a comprehensive cosmological picture still lacks a baryogenesis mechanism. 
This requires further model building, since a previously generated baryon asymmetry is typically diluted $\propto (\Tp/\TRH)^3$ due to the large entropy injection.
We will return to these exciting questions in future work.

\acknowledgments
We thank D.~Bödeker for numerous discussions and valuable comments on the manuscript.
DS thanks P.~Schicho for correspondence on the \texttt{DRalgo} implementation and M.~Kierkla for discussions about bubble nucleation. 
We acknowledge support by
the Deutsche Forschungsgemeinschaft (DFG, German Research Foundation) through
the CRC-TR 211 `Strong-interaction matter under extreme conditions' --
project no.\ 315477589 -- TRR 211.
DS is supported by the DFG through the Emmy Noether Programme, project no. 548044346.

\appendix

\section{EFT matching relations}\label{app:matching} 
In this section, we list the full expressions for the soft-scale matching relations at NLO in the CC $U(1)_\rmii{B-L}$ model, generated via \texttt{DRalgo}~\cite{Ekstedt:2022bff}. As in the main text, 3d effective parameters are supplemented with a subscript \enquote{3}, while parameters without it denote the 4d input parameters. At $\mathcal{O}(\gbl^4)$, we have 
\begin{widetext}
\begin{align}
    \mPhiThree^2 &= \frac{T^2}{12} \Bigl(4 \lamphi + 12 \gbl^2 - 2 \lamp\Bigr)  - \frac{T^2}{(4\pi)^2} \Biggl[\frac{2}{3} \lamp^2 \Bigl(3 c_+ + L_b\Bigr) + \frac{1}{36}  \Bigl(120 \lamphi^2 L_b - 96 \gbl^2 \lamphi (1 + 3 L_b) \\
    &\phantom{==} + 12 \gbl^4 (100 L_b - 16 L_f) + 72 c_+ (4 \lamphi^2 - 4 (2\gbl)^2  \lamphi + 3 (2\gbl)^4 )\Bigr) \nonumber\\
    &\phantom{==}- \frac{1}{24} \lamp \biggl(2 \Bigl((1 + 12 c_+) g_1^2 + 3 (1 + 12 c_+) g_2^2 + 3 L_f y_t^2 \Bigr) \nonumber\\
    &\phantom{==}+ L_b \Bigl(3 g_1^2 + 9 g_2^2 - 24 \lamh + 16 \lamphi + 18 y_t^2 - 12 (2\gbl)^2\Bigr)\biggr)\Biggr] \nonumber\\
        &\phantom{==}+ \frac{1}{(4\pi)^2} \ln\left(
        \frac{\mu_3}{\mu}\right) \Bigl(-g_{1,3}^2 \lampThree - 2 \lampThree^2 - 8 \lamphiThree^2 + 8 (2\gBLThree)^2 \lamphiThree  -4 (2\gBLThree)^4 - \frac{1}{2}(\hThreePrime)^2 - \frac{3}{2} (h_3'')^2 \nonumber \\
        &\phantom{==}+ 3 g_{2,3}^2 (-\lampThree + 2 h_3'') - \frac{1}{2} h_3^2 + \hThreeTilde^2\Bigr) \, , \nonumber\\[0.5em]
    \mD^2 &= (2 \gbl T)^2 \Biggl[1 - \frac{1}{(4\pi)^2}  
    \biggl(\frac{4}{3}  \lamp  
    - \frac{8}{3}\lamphi 
    + \frac{8}{3} g_3^2 
    + 3 g_2^2
    + \frac{1}{3} y_t^2
    \\
    &\phantom{= \frac{(2 \gbl T)^2}{3} \Biggl[1 - \frac{1}{(4\pi)^2}  
    \biggl(\frac{4}{3} \lamp} 
    + 4\gbl^2\left(\frac{2}{3} L_b + \frac{16}{3} L_f - \frac{40}{9}\right)
    + g_1^2 \left(\frac{32}{9} L_f - 1\right)
    \biggr)\Biggr] \, ,\\[0.5em]
    (\mDPrime)^2 &= \frac{11}{6} g_1^2 T^2 - \frac{g_1^2 T^2}{(4\pi)^2}\Biggl[\frac{22}{3} g_3^2 + \frac{9}{8} g_2^2 - \lamh + \frac{1}{6} \lamp + \frac{11}{12} y_t^2 \\
    &\phantom{= \frac{11}{6} g_1^2 T^2 - \frac{g_1^2 T^2}{(4\pi)^2}\Biggl[\frac{22}{3} g_3^2(} + \gbl^2\left(\frac{8}{9}L_b + \frac{136}{9} L_f - \frac{64}{9}\right)
    + g_1^2 \left(\frac{11}{36} L_b + \frac{110}{9} L_f - \frac{155}{24}\right)
    \Biggr]\,,\\[0.5em]
    (\mDTilde)^2 &= \frac{4}{3} g_1 \gbl T^2 - \frac{g_1 \gbl T^2}{(4\pi)^2} \Biggl[\frac{8}{3} g_3^2 + 3 g_2^2 + \frac{5}{6} y_t^2 + \frac{8}{9} \gbl^2 \left(L_b + 17 L_f - 4\right) + \frac{1}{9} g_1^2 \left(L_b + 94 L_f - 41\right)\Biggr] \,,\\[0.5em]
    \gBLThree^2 &= \gbl^2 T \left[1 - \frac{\gbl^2}{3 (4 \pi)^2}\left(4 L_b + 32 L_f\right)\right] \, , \\[0.5em]
    g_{1,3}^2 &= g_1^2 T \left[1 - \frac{g_1^2}{6(4\pi)^2} \bigl(L_b + 40 L_f\bigr)\right] \, ,\\[0.5em]
    g_{2,3}^2 &= g_2^2 T \left[1 + \frac{g_2^2}{6(4\pi)^2} \bigl(4 + 43 L_b - 24 L_f\bigr)\right] \, ,\\[0.5em]
    \lamphiThree &= T \Biggl[\lamphi + \frac{1}{(4\pi)^2}\biggl(16\gbl^4 (2 - 3 L_b) + L_b\left(24 \gbl^2 \lamphi  - 10\lamphi^2 - \lamp^2\right)\biggr)\Biggr] \, ,\\[0.5em]
    \lampThree &= \lamp T \Biggl[1 + \frac{1}{(4\pi)^2}\left(L_b \left(\frac{3}{4} g_1^2 + \frac{9}{4} g_2^2- 6 \lamh + 2 \lamp - 4 \lamphi + 3 (2 \gbl)^2\right) - 3 L_f y_t^2 \right) \Biggr] \, ,\\[0.5em]
    \kappa_3 &= \frac{32 \gbl^4 T}{9 \pi^2} \, ,\\[0.5em]
    \kappa_3^\prime &= -\frac{371 g_1^4 T}{72 \pi^2},\\[0.5em]
    h_3 &= 2 (2 \gbl)^2 T \left[1 - \frac{1}{(4\pi)^2} \left(\frac{\gbl^2}{3}\Bigl(4 (L_b - 4) + 32(L_f - 1)\Bigr) - 8 \lamphi\right)\right] \, , \\[0.5em]
    \hThreePrime &= -\frac{g_1^2 \lamp T}{8 \pi^2} \,,\\[0.5em]
    \hThreeTilde &= -\frac{4 g_1 \gbl^3 (L_f-1) T}{3 \pi^2} \, ,\\[0.5em]
    h_3'' &= -\frac{g_2^2 \lamp T}{8 \pi^2}\,.
\end{align}
\end{widetext}
In addition to the scalar mass parameter $\mPhiThree^2$, we list the $\UBL$ and $U(1)_\rmii{Y}$ Debye masses $\mD$, $\mDPrime$, as well as the off-diagonal term $\mDTilde$.
The 3d gauge couplings of the $\UBL$, $U(1)_\rmii{Y}$, and $SU(2)_\rmii{L}$ sectors read $\gBLThree$, $g_{1,3}$, and $g_{2,3}$.
The effective couplings between the scalar $\varphi$ and the temporal gauge boson modes are $h_3$, $\hThreePrime$, $h_3^{\prime\prime}$, and $\hThreeTilde$, while $\kappa_3$, $\kappa'_3$ characterize the quartic terms of longitudinal gauge modes.

In the relations above, we have introduced
\begin{align}
    L_b &\equiv 2 \ln\left(\frac{\mu}{T}\right) - 2 \big(\ln(4\pi) - \gamma_\rmii{E} \big) \, ,\\
    L_f &= L_b + 4\ln 2 \,, \\
    c_+ &= c + \log\left(\frac{3T}{\mu}\right)\,,\\
    c &= \frac{1}{2} \left(\ln\frac{8\pi}{9} + (\ln \zeta_2)' - \gamma_\rmii{E}\right) \, ,
\end{align}
where $\gamma_\rmii{E}$ is the Euler-Mascheroni constant, and $(\ln\zeta_s)' = \zeta'(s)/\zeta(s)$ with $\zeta_s$ being the Riemann zeta function.

\bibliographystyle{apsrev4-1}
\bibliography{biblio.bib}
\end{document}